\documentclass[twoside,twocolumn,9pt]{article}
\usepackage{extsizes}
\usepackage[super,sort&compress,comma]{natbib} 
\usepackage[version=3]{mhchem}
\usepackage[left=1.5cm, right=1.5cm, top=1.785cm, bottom=2.0cm]{geometry}
\usepackage{balance}
\usepackage{mathptmx}
\usepackage{sectsty}
\usepackage{graphicx} 
\usepackage{lastpage}
\usepackage[format=plain,justification=justified,singlelinecheck=false,font={stretch=1.125,small,sf},labelfont=bf,labelsep=space]{caption}
\usepackage{float}
\usepackage{fancyhdr}
\usepackage{fnpos}
\usepackage[english]{babel}
\addto{\captionsenglish}{%
}
\usepackage{array}
\usepackage{droidsans}
\usepackage{charter}
\usepackage[T1]{fontenc}
\usepackage[dvipsnames]{xcolor}
\usepackage{setspace}
\usepackage[compact]{titlesec}
\usepackage{hyperref}

\usepackage{bm}

\newcommand{\sint}{\sin\theta}
\newcommand{\cost}{\cos\theta}

\newcommand{\cminv}{cm$^{-1}$}
\newcommand{\uranyl}{UO$^{2+}_2$}
\newcommand{\UFive}{$^{235}$UO$^{2+}_2$}
\newcommand{\UEight}{$^{238}$UO$^{2+}_2$}

\definecolor{cream}{RGB}{222,217,201}

\begin{document}

\pagestyle{fancy}
\thispagestyle{plain}
\fancypagestyle{plain}{
\renewcommand{\headrulewidth}{0pt}
}

\makeFNbottom
\makeatletter
\renewcommand\LARGE{\@setfontsize\LARGE{15pt}{17}}
\renewcommand\Large{\@setfontsize\Large{12pt}{14}}
\renewcommand\large{\@setfontsize\large{10pt}{12}}
\renewcommand\footnotesize{\@setfontsize\footnotesize{7pt}{10}}
\makeatother

\renewcommand{\thefootnote}{\fnsymbol{footnote}}
\renewcommand\footnoterule{\vspace*{1pt}%
\color{cream}\hrule width 3.5in height 0.4pt \color{black}\vspace*{5pt}} 
\setcounter{secnumdepth}{5}

\makeatletter 
\renewcommand\@biblabel[1]{#1}            
\renewcommand\@makefntext[1]%
{\noindent\makebox[0pt][r]{\@thefnmark\,}#1}
\makeatother 
\renewcommand{\figurename}{\small{Fig.}~}
\sectionfont{\sffamily\Large}
\subsectionfont{\normalsize}
\subsubsectionfont{\bf}
\setstretch{1.125} 
\setlength{\skip\footins}{0.8cm}
\setlength{\footnotesep}{0.25cm}
\setlength{\jot}{10pt}
\titlespacing*{\section}{0pt}{4pt}{4pt}
\titlespacing*{\subsection}{0pt}{15pt}{1pt}

\fancyfoot{}
\fancyfoot[LO,RE]{\vspace{-7.1pt}\includegraphics[height=9pt]{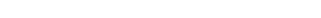}}
\fancyfoot[CO]{\vspace{-7.1pt}\hspace{13.2cm}\includegraphics{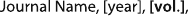}}
\fancyfoot[CE]{\vspace{-7.2pt}\hspace{-14.2cm}\includegraphics{head_foot/RF}}
\fancyfoot[RO]{\footnotesize{\sffamily{1--\pageref{LastPage} ~\textbar  \hspace{2pt}\thepage}}}
\fancyfoot[LE]{\footnotesize{\sffamily{\thepage~\textbar\hspace{3.45cm} 1--\pageref{LastPage}}}}
\fancyhead{}
\renewcommand{\headrulewidth}{0pt} 
\renewcommand{\footrulewidth}{0pt}
\setlength{\arrayrulewidth}{1pt}
\setlength{\columnsep}{6.5mm}
\setlength\bibsep{1pt}

\makeatletter 
\newlength{\figrulesep} 
\setlength{\figrulesep}{0.5\textfloatsep} 

\newcommand{\topfigrule}{\vspace*{-1pt}%
\noindent{\color{cream}\rule[-\figrulesep]{\columnwidth}{1.5pt}} }

\newcommand{\botfigrule}{\vspace*{-2pt}%
\noindent{\color{cream}\rule[\figrulesep]{\columnwidth}{1.5pt}} }

\newcommand{\dblfigrule}{\vspace*{-1pt}%
\noindent{\color{cream}\rule[-\figrulesep]{\textwidth}{1.5pt}} }

\makeatother

\twocolumn[
  \begin{@twocolumnfalse}
{\includegraphics[height=30pt]{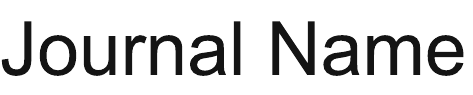}\hfill\raisebox{0pt}[0pt][0pt]{\includegraphics[height=55pt]{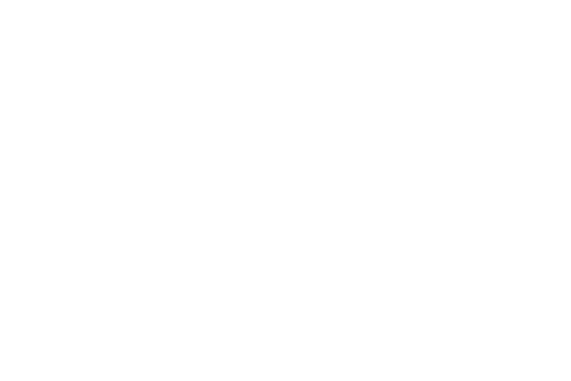}}\\[1ex]
\includegraphics[width=18.5cm]{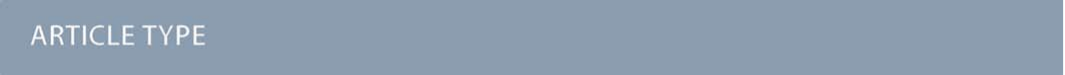}}\par
\vspace{1em}
\sffamily
\begin{tabular}{m{4.5cm} p{13.5cm} }

\includegraphics{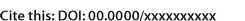} & \noindent\LARGE{\textbf{Isotope-selective ultrafast vibrational excitation of the uranyl ion using quantum optimal control$^\dag$}} \\
\vspace{0.3cm} & \vspace{0.3cm} \\

 & \noindent\large{Juan E. Arias-Martinez,$^a$ Mi'Kayla Word,$^a$ Patrick J. Skrodzki,$^b$ Pamela Bowlan,$^{\text{\ddag} b}$ Mark W. Smith,$^c$ Laura M. McCaslin,$^{\text{*} a}$ and Constantin Brif\,$^{\text{*} a}$} \\

\includegraphics{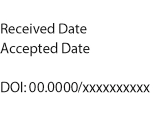} & \noindent\normalsize{Since the early days of  ultrafast pulse shaping technology, scientists have sought to tailor laser pulses to precisely control molecular dynamics. Theoretical calculations have played a key role towards this goal by providing insights into the control mechanisms. However, accurately modeling the laser-driven quantum dynamics in molecules remains a challenge and particularly so for the outstanding problem of spectroscopically differentiating the dynamics of isotopologues containing heavy elements. In this work, we present a theoretical framework for isotope-selective quantum control of ultrafast vibrational processes in the uranyl ion, enabling us to design optimally shaped IR pulses that steer the dynamics in a manner that enhances, on demand, a spectroscopic signature of \UFive{} over \UEight{} or vice versa. Our approach combines high-level electronic structure theory, simulations of vibrational quantum dynamics driven by a time-dependent IR pulse in a non-perturbative regime, and global methods for multiobjective optimization. Through this numerical analysis, we discover an optimal control mechanism that employs ultrafast vibrational excitation of the IR-active asymmetric stretch mode of UO$_{2}^{2+}$ followed by isotope-selective de-excitation, producing a large relative difference in the residual population of the first excited vibrational state between the two isotopologues. This effect, which can be detected spectroscopically, is stronger if ions are initially aligned by a preliminary pulse. While the isotope-selective spectral enhancement reported here is calculated in a small, gas-phase model system, the key findings can translate to larger uranyl complexes and condensed-phase environments, provided that vibrational coherence times are extended to about $2$~ps by cooling.}

\end{tabular}
 \end{@twocolumnfalse} \vspace{0.6cm}
  ]

\renewcommand*\rmdefault{bch}\normalfont\upshape
\rmfamily
\section*{}
\vspace{-1cm}

\footnotetext{$^\dag$Supplementary information available. See DOI: 00.0000/00000000.}
\footnotetext{$^a$\textit{Sandia National Laboratories, Livermore, CA 94550, USA. \\ E-mail: lmmccas@sandia.gov, cnbrif@sandia.gov}}
\footnotetext{$^b$\textit{Los Alamos National Laboratory, Los Alamos, New Mexico 87545, USA}}
\footnotetext{$^c$\textit{Sandia National Laboratories, Albuquerque, NM 87185, USA}}
\footnotetext{$^{\text{\ddag}}$\textit{Present address: SLAC National Accelerator Laboratory, Menlo Park, CA 94025, USA}}




\section{Introduction}
\label{sec:intro}

The development of ultrafast light pulses and pulse shaping technology has driven a revolution in control of quantum phenomena on the atomic and molecular scales.\cite{Warren1993, Weiner2000, Rabitz2000, Brixner2003, Nuernberger2007, Balint2008, Silberberg2009, Brif2010, Brif2011, Shapiro2012, Sola2015, Glaser2015, Koch2019}
In particular, in quantum optimal control (QOC) of molecular processes, the evolution of a system is steered towards a desired outcome (e.g., maximizing the branching ratio of a photochemical reaction or the population of a target excited state) by applying an ultrafast laser pulse, whose shape is specifically tailored to excite an interference pattern of multiple quantum pathways, which best achieves the control objective.\cite{Shi1988, Peirce1988, Shi1989, Kosloff1989, Judson1992}

Among many applications of QOC,\cite{Brif2010} we are particularly interested in the capability to distinguish between similar quantum systems by directing their laser-driven dynamics to observably different states.\cite{Li2002, Li2005, Li2006, Beltrani2009} This type of QOC, referred to as optimal dynamic discrimination (ODD), has been successfully applied to a variety of problems, including selective photofragmentation of organometallic molecules in the gas phase,\cite{Bergt2002} selective multiphoton electronic excitation of complex molecules in solution,\cite{Brixner2001} selective control of coherent anti-Stokes Raman spectra in a mixture of species,\cite{Konradi2006, McGrane2009, Moore2012, Zhang2013, vanRhijn2011} selective excitation of multiple fluorophores in two-photon excitation fluorescence microscopy,\cite{Tada2007, Isobe2009} differentiation of dyes with overlapping one-photon spectra,\cite{Tkaczyk2010} selective control of fluorescence depletion signals from similar flavin molecules\cite{Roth2009, Petersen2010, Roslund2011} and tryptophan-containing dipeptides\cite{Afonina2013} in aqueous solution, and isotope-selective ionization of alkali dimers in the gas phase.\cite{Lindinger2004a, Lindinger2004b, Vetter2005, Weber2004, Lindinger2005a, Lindinger2005b} In this work, we build upon these earlier advances by extending ODD, through a theoretical analysis, to isotope-selective control of a species that contains uranium.

While a variety of experimental techniques for manipulating dynamical processes in molecules have been developed, differing in the specific target system, the aggregate state, and the laser set-up involved, claiming the true ``quantumness'' of control implies an understanding of the relationship between the dynamics and the structure of the laser pulse that induced them. The sheer complexity of real chemical systems \textemdash{} their size, quantum nature, and environment \textemdash{} hinders the direct use of theoretical modeling in QOC experiments. Nonetheless, theoretical analyses have played a key role in understanding the physical principles and mechanisms underlying quantum control.\cite{Mitra2003, Beltrani2009, vanRhijn2011, vanRhijn2010, Petersen2010, Mitric2009, Lindinger2005b, Leibscher2001, Ohtsuki2007, Schafer2008, Kurosaki2022, Abe2005, Prokhorenko2007, Corrales2014, Giri2022, Rahaman2024, Garcia-Vela2025, Ishii2024, Arcos2024, Sola2024} Furthermore, advances in the accuracy and efficiency of electronic structure calculations, quantum dynamics simulations, and optimization algorithms continue to expand the range of applicability of these analyses and the insight they are able to provide.

As mentioned above, an important application of quantum control is ODD of isotopologues, which has been investigated both experimentally\cite{Lindinger2004a, Lindinger2004b, Vetter2005, Weber2004, Lindinger2005a, Lindinger2005b} and theoretically\cite{Leibscher2001, Ohtsuki2007, Schafer2008, Kurosaki2022}, but only for relatively light elements. In the much more challenging context of heavy elements, the development of isotopologue detection methods based on non-destructive laser control and spectroscopic measurements could have profound impacts on nuclear non-proliferation where expensive, destructive techniques are the state-of-the-art.\cite{Doucet2011, Cremers2012, Chan2013, Taylor2014, Bhatt2018, Hartig2017, Burger2021, Chan2021, Yu2025}

Specifically, in this work, we theoretically investigate the use of ultrafast vibrational spectroscopy, equipped with QOC, as a promising method for differentiating signatures of \ce{^{235}U} and \ce{^{238}U} isotopologues of the uranyl ion. To that end, we combine high-level electronic structure theory, quantum dynamics simulations, and global optimization algorithms to design IR control pulses capable of producing a large relative difference in the excited vibrational state populations between \UFive{} and \UEight. A subsequent IR probe pulse translates the isotopic differences in nuclear dynamics into distinctions between \UFive{} and \UEight{} spectroscopic signals. In this study, we use a reduced two-dimensional model of the vibrational motion throughout the optimization and the full three-dimensional vibrational model for computing the effects of the optimal control pulse and the probe pulse. We also neglect the effects of an environment. While taking into account the role of the environment is a crucial challenge to the realization of QOC in real scenarios, understanding the connection between a laser pulse and the resulting dynamics in the core quantum system remains essential for advancing the predictive power of quantum control simulations.

It is likely that, by utilizing QOC, other time-resolved or multi-dimensional spectroscopy techniques that are sensitive to vibrational populations could also display isotope-dependent signatures. In finding that vibrational differences between uranium isotopologues can be achieved and detected spectroscopically, and establishing that pulse optimizations carried out  efficiently in reduced-dimensionality models of the system can be leveraged for simulations of field-driven dynamics incorporating additional degrees of freedom, this work represents a significant step forward in the development of new QOC methods for non-destructive spectroscopic discrimination of heavy-element isotopologues.

\section{Computational methods}
\label{sec:comp-methods}

Throughout this work we use the Born--Oppenheimer approximation. As elaborated on in Section S1.1, optimized bond lengths and harmonic frequencies are found to change little going from coupled-cluster singles, doubles, and full triples, CCSDT, to a perturbative treatment of the triples,\cite{Raghavachari1989} CCSD(T), so we compute the potential energy and dipole surfaces with the latter. The correlation treatment includes both the valence (O: 2s2p and U: 5f6s6p6d) and outer-core (U: 5s5p5d) electrons; the latter are often found to have a considerable effect in energetics and equilibrium structures.\cite{Pierloot2003, LiManni2019, Altun2023, Neugebauer2023a, Chamkin2023} All our electronic structure calculations take into account scalar relativistic effects through the spin-free exact two-component model (X2C),\cite{Dyall1997, Liu2009, Kutzelnigg2005, Ilias2007, Saue2011, Liu2021} and employ double-zeta bases consistent with outer-core correlation in uranium (O: cc-pVDZ-X2C, U: cc-pwCVDZ-X2C), re-contracted for use with X2C.\cite{Dunning1989, Peterson2015, Feng2017, Pritchard2019} Electronic structure calculations are carried out in the CFOUR v2.1 program package.\cite{CFOUR2020} Quantum dynamics calculations are carried out with the Multi-Configurational Time-Dependent Hartree (MCTDH) method implemented in the \texttt{Heidelberg} package (v8.6.7).\cite{MCTDH2000, MCTDH2012} The ground and excited vibrational eigenstates, used to initialize MCTDH calculations and obtain state populations, are computed with the improved relaxation algorithm.\cite{Meyer2006a} The optimizations of the control pulse parameters are carried out with the Multiobjective Evolutionary Algorithm Based on Decomposition (MOEA/D), \cite{Zhang2007} as implemented in the massively parallel optimization package \texttt{pagmo}.\cite{Biscani2020} Refer to the supplementary information (SI) for further details on the electronic structure, quantum dynamics, and pulse parameter optimizations.

\section{Simulating laser-driven quantum dynamics} \label{sec:model}

\begin{figure}[t]
\centering
  \includegraphics[width = 0.98\linewidth]{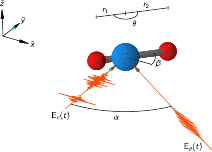}
  \caption{Coordinate frame and control/probe scheme for \uranyl. Oxygen atoms are in red and the uranium atom is in blue. The internuclear axis is placed in the $xy$-plane at an angle $\beta$ from the $x$-axis, with the uranium atom at the origin. A strong, shaped IR pulse $\mathbf{E}_{\mathrm{c}}(t)$, propagating along the $y$-axis, controls the excitation of the asymmetric stretch mode. After a delay, a weak IR pulse $\mathbf{E}_{\mathrm{p}}(t)$, propagating in the $xy$-plane at an angle $\alpha$ from the control pulse, probes the excited vibrational dynamics. Both control and probe pulses are linearly polarized in the $xy$-plane.}
  \label{fig:UO2}
\end{figure}

One of the key computational components of this study is simulating the quantum dynamics of the nuclear wavepacket of \uranyl{} driven by the time-dependent electric field of a laser pulse. These dynamics are governed by the Hamiltonian of the form\cite{Mukamel1995}
\begin{align} \label{eq:H_full}
    H(\mathbf{r},t) &= H_0(\mathbf{r}) + H_{\mathrm{int}}(\mathbf{r},t),
\end{align}
where $\mathbf{r}$ denotes the nuclear coordinates and $t$ is time. The first term in eqn~\eqref{eq:H_full} is the field-free Hamiltonian, $H_0(\mathbf{r}) = T(\mathbf{r}) + V(\mathbf{r})$, composed of the nuclear kinetic energy, $T(\mathbf{r})$, and the potential energy of the ground electronic state, $V(\mathbf{r})$. The second term in eqn~\eqref{eq:H_full} is
the semi-classical Hamiltonian for light-matter interaction, which in the dipole approximation reads\cite{Mukamel1995}
\begin{equation} \label{eq:H_int}
    H_{\mathrm{int}}(\mathbf{r},t) = -\bm{\mu}(\mathbf{r}) \cdot \mathbf{E}(t) .
\end{equation}
Here, $\bm{\mu}(\mathbf{r})$ is the dipole moment and $\mathbf{E}(t)$ is the time-dependent electric field of the laser.
Considering only the vibrational motion, the  nuclear kinetic energy in atomic units and using valence coordinates $\mathbf{r} = (r_1, r_2, \theta)$,\cite{Zuniga1999} visualized in Fig.~\ref{fig:UO2}, takes the form
\begin{align} \label{eq:T}
    T = &\frac{1}{2\mu_{\text{UO}}} \left[  
    \left( \frac{1}{r_1^2} + \frac{1}{r_2^2}\right) j^2  - \frac{\partial^2}{\partial r_{1}^2} 
    - \frac{\partial^2}{\partial r_{2}^2} \right] \nonumber\\
    - &\frac{1}{m_{\text{U}}} \left[ \cost \frac{\partial^2}{\partial r_1 \partial r_2} + \frac{1}{2 r_1 r_2} \left( \cost j^2 + j^2 \cost \right) \right] \nonumber \\
    + &\frac{1}{m_{\text{U}}} \left[ \left( \frac{1}{r_1} \frac{\partial}{\partial r_2} + \frac{1}{r_2} \frac{\partial}{\partial r_1} \right)
    \left( \sint \frac{\partial}{\partial \theta} + \cost \right) \right] , 
\end{align}
where $m_{\text{U}}$ is the mass of the U atom, $\mu_{\text{UO}} = m_\text{U} m_\text{O}/(m_\text{U} + m_\text{O})$ is the reduced mass of the \ce{UO} diatom,
and $j^2$ is the squared angular momentum associated with the bending of the OUO angle $\theta$:
\begin{align}
    j^2 =& -\frac{1}{\sint} \frac{\partial}{\partial \theta} \sint \frac{\partial}{\partial \theta} .
\end{align}
Within the Born--Oppenheimer approximation, isotope dependence enters the vibrational dynamics only through the mass parameters in the kinetic-energy operator of eqn~\eqref{eq:T}.

Triggering the asymmetric stretch mode is the most promising means of inducing maximal differences between the isotopologues' vibrational dynamics, since it exhibits the largest differences in frequencies between the isotopologues, as well as the strongest IR absorption (see SI, Tables S2 and S5). To render the optimization of the control pulse $\mathbf{E}_{\mathrm{c}}(t)$ tractable, in iterations of the optimization algorithm we compute the control field's effect on the vibrational dynamics in a reduced two-dimensional (2D) model that only considers the $r_1$ and $r_2$ coordinates that represent the two \ce{U-O} bond lengths. After the optimization is completed, the effects of the optimal control pulse and the probe pulse $\mathbf{E}_{\mathrm{p}}(t)$ are computed in the full three-dimensional (3D) vibrational model which also includes the \ce{O-U-O} bend degree of freedom $\theta$ (Fig.~\ref{fig:UO2}). In the 3D model, we set a coordinate frame with the uranium atom at the origin and the internuclear axis placed in the $xy$-plane at an angle $\beta$ from the $x$-axis (Fig.~\ref{fig:UO2}). In this coordinate frame, \uranyl{} interacts with a linearly polarized control pulse whose wavevector is set along the $y$-axis and electric field vector is $\mathbf{E}_{\mathrm{c}}(t) = - E_{\mathrm{c}}(t) \hat{\mathbf{x}}$. The respective interaction Hamiltonian is
\begin{align}
    H_{\mathrm{int, c}}(t) &= E_{\mathrm{c}}(t) \left[\cos(\beta) \mu_{\parallel} - \sin(\beta) \mu_{\perp} \right] ,
\end{align}
where $\mu_{\parallel} = \cos(\beta)\mu_x + \sin(\beta)\mu_y$ and $\mu_{\perp} = -\sin(\beta)\mu_x + \cos(\beta)\mu_y$ are, respectively, the components of the dipole moment parallel and perpendicular to the internuclear axis. Subsequently, \uranyl{} interacts with a linearly polarized probe pulse whose wavevector is set at an angle $\alpha$ from the $y$-axis and electric field vector is $\mathbf{E}_{\mathrm{p}}(t) = - E_{\mathrm{p}}(t) [\cos(\alpha) \hat{\mathbf{x}} + \sin(\alpha) \hat{\mathbf{y}}]$. The respective interaction Hamiltonian is
\begin{align}
    H_{\mathrm{int, p}}(t) &= E_{\mathrm{p}}(t) \left[\cos(\alpha - \beta) \mu_{\parallel} + \sin(\alpha - \beta) \mu_{\perp} \right].
\end{align}

When \uranyl{} is oriented such that the internuclear axis is along the $x$-axis ($\beta = 0$), the control field couples only to the $\mu_{\parallel}$ component and triggers the asymmetric stretch mode. Conversely, when \uranyl{} is oriented such that the internuclear axis is along the $y$-axis ($\beta = \pi/2$), the control field couples only to the $\mu_{\perp}$ component and triggers the bend mode. It is possible to induce a high degree of molecular alignment\cite{Stapelfeldt2003} by an additional pulse preceding the control pulse, as demonstrated in a number of experiments.\cite{Fleischer2006, Ren2014, Kupper2014, Pentlehner2013} In the case where this approach is employed, we consider only ions whose internuclear axis is perfectly aligned along the $x$-axis, \emph{i.e.\@} $\beta = 0$. Otherwise, we average the effects of the applied control and probe pulses over an ensemble of ions that are randomly oriented with respect to the laser field, \emph{i.e.\@} $\beta$ is uniformly distributed in $[0, \pi]$. In Section~\ref{sec:res}, we present results of quantum dynamics simulations for both of these cases.

The MCTDH nuclear wavepacket is initialized at the start time $t_{\mathrm{s}} = 0$ in its vibrational ground state $|\psi_0\rangle$ and then propagated under the influence of the control field until the final time $t_{\mathrm{f}}$. The control pulse is composed of two sequential sub-pulses: $E_{\mathrm{c}}(t) = E_1(t) + E_2(t)$, each of which has the form\cite{Grace2006,Grace2007}
\begin{equation} \label{eq:E_full}
    E_i(t) = E_{0,\mathrm{c}}\, 
    \exp\left[ \frac{-(t - \tau_i)^2}{2\sigma_i^2}\right] 
    \sum_{n = -M}^{M} a_{i, n} \cos \left[ (\omega_i  + n\Delta_i) t + \phi_{i, n} \right], 
\end{equation}
for $i = 1,2$. In eqn~\eqref{eq:E_full}, $E_{0,\mathrm{c}}$ is a constant factor that multiplies a Gaussian envelope centered at $\tau_i$ and with a root-mean-square width $\sigma_i$. To ensure a reasonable rise time for the first sub-pulse and a time delay between the sub-pulses, we set $\tau_1 = 4 \sigma_1$ and $\tau_2 = \tau_1 + \Delta\tau$. Each sub-pulse contains $2M + 1$ frequency components with amplitudes $a_{i,\;n}$, phases $\phi_{i,\;n}$ and frequencies spaced uniformly by step $\Delta_i$ around the central frequency $\omega_i$.

\begin{table}[hb]
\small
  \caption[Control-pulse parameters serving as variables in the optimization protocol]{Control-pulse parameters serving as variables in the optimization protocol. $\bar{\omega}^{(\mathrm{f})}_{\mathrm{a}}$ is the isotopologue-average of the fundamental frequency for the asymmetric stretch mode (see Table~S5). Trial optimizations were performed with $D_{\mathrm{low}} = 0$ and $D_{\mathrm{low}} = 0.1$; the final results use the settings specified in Section~\ref{sec:opt}.}
  \label{tbl:OptParams}
  \renewcommand{\arraystretch}{1.2}
  \begin{tabular*}{0.48\textwidth}{@{\extracolsep{\fill}}lll}
    \hline
    Parameter & Description & Bounds \\
    \hline
    \ $\sigma_{i}$ & sub-pulse widths & [30 fs, 100 fs] \\
    \ $\Delta\tau$ & delay between sub-pulses & [$\sigma_1 + \sigma_2$, $\sigma_1 + \sigma_2 + 400$~fs] \\
    \ $\omega_{i}$ & central frequencies & $[0.9, 1.1]\, \bar{\omega}^{(\mathrm{f})}_{\mathrm{a}}$ \\
    \ $\Delta_{i}$ & frequency spacings & $[D_{\mathrm{low}}, 0.25]\, \bar{\omega}^{(\mathrm{f})}_{\mathrm{a}}$ \\
    \ $a_{i, n}$ & component amplitudes & [0.0, 1.0] \\
    \ $\phi_{i, n}$ & component phases & [0.0, $2\pi$] \\
    \hline
  \end{tabular*}
\end{table}

\begin{figure*}[htbp]
\centering
    \includegraphics[width = 0.8\linewidth]{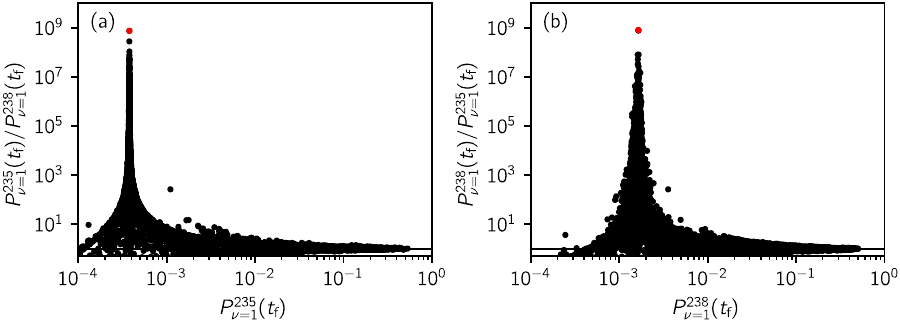}
	\caption{Scatter plots showing pairs of objective values $(J_1, J_2)$ for all control solutions evaluated in the 2D model in (a) optimization (I) and (b) optimization (II). The emergence of a Pareto front that represents the trade-off between the competing objectives is seen in both plots, but the front boundary is smoother in (a). The optimal solution selected for each optimization, shown with a red dot, is the one with the maximum $J_2$ value (the maximum population ratio). The effects of these optimal control pulses on vibrational dynamics in \UFive{} and \UEight{} are discussed in Section~\ref{sec:optimal_dynamics}.}
	\label{fig:Pareto}
\end{figure*}

Table~\ref{tbl:OptParams} summarizes the control-pulse parameters, which are optimization variables, and bounds on their values. Since the amplitudes $a_{i,\;n}$ are bounded by the interval $[0.0,1.0]$, the maximum strength of the control field is largely determined by the factor $E_{0,\mathrm{c}}$. In all optimizations reported here, we use fixed values $E_{0,\mathrm{c}} = 1.0 \times 10^9$~V/m and $M = 2$. The selected parameterization is a trade-off between the goal of affording the control field sufficient flexibility to drive coherent vibrational dynamics resulting in isotopic differentiation, and the need to maintain a manageable number of optimization parameters.

\section{Results}
\label{sec:res}

\subsection{Optimization objectives and optimal solutions} 
\label{sec:opt}

\begin{figure*}[t!]
\centering
  \includegraphics[width = 0.728\linewidth]{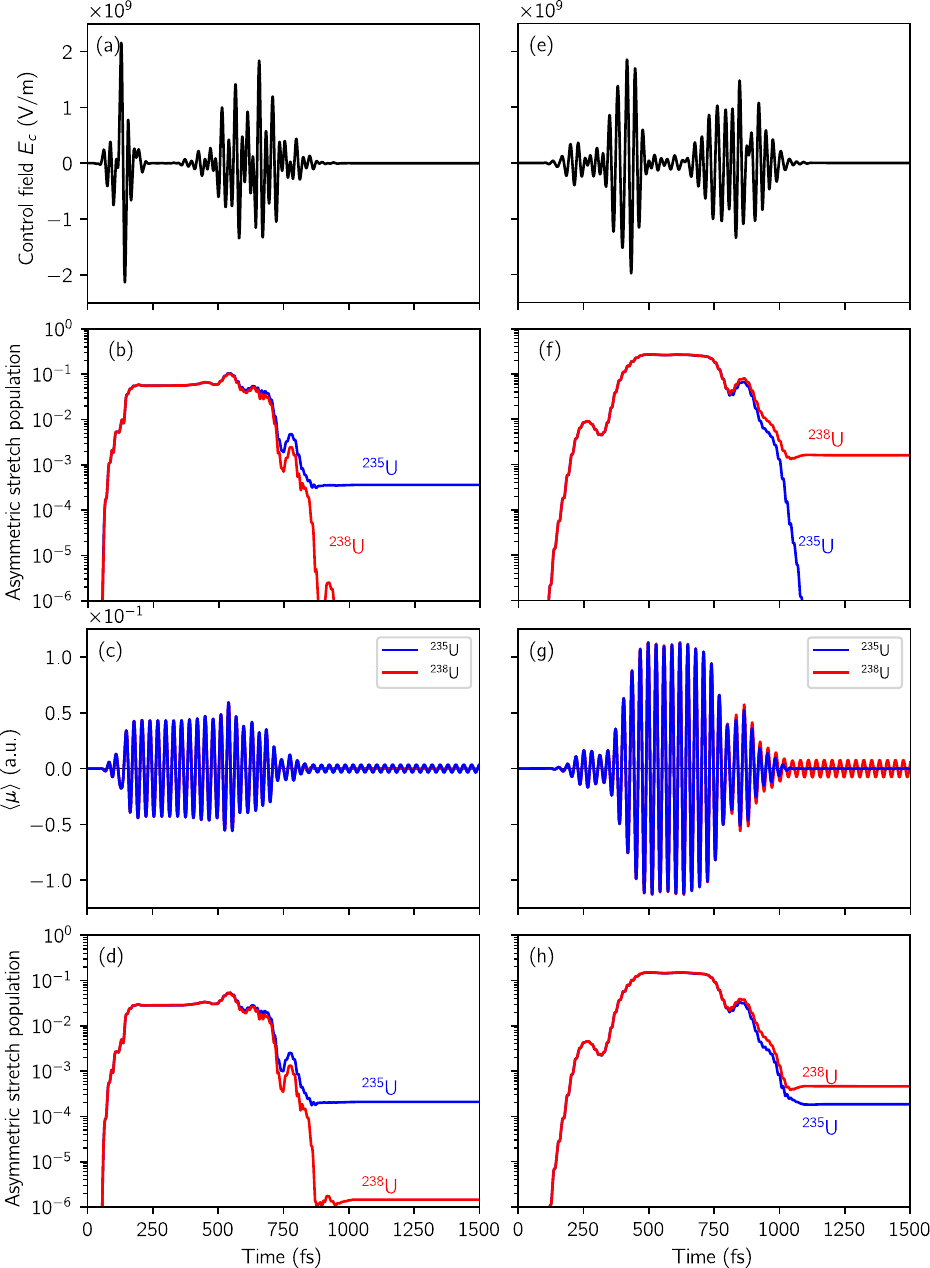}
  \caption{Optimal control fields and details of control-driven \uranyl{} vibrational dynamics evaluated in the 3D model. Plots in the left and right columns show results for optimizations (I) and (II), respectively. (a), (e) The time-dependent optimal control fields. (b), (f) The time-dependent populations of the first excited vibrational state of the asymmetric stretch mode in the case with perfect alignment ($\beta = 0$). (c), (g) The time-dependent expectation values of the dipole moment in the case with perfect alignment. (d), (h) The time-dependent populations of the first excited vibrational state of the asymmetric stretch mode obtained by averaging over $\beta \in [0, \pi]$ in the case with random orientation of the internuclear axis.}
  \label{fig:Pop_opt}
\end{figure*} 

Our goal is to maximize the vibrational excitation of one isotopologue (denoted as $A$), while minimizing the vibrational excitation of its counterpart (denoted as $B$). Through a number of trials, we found that the best way to achieve this goal is by simultaneously optimizing two quantum control objectives:\cite{Bonacina2007, Weber2007, Chakrabarti2008a, Chakrabarti2008b, Gollub2009, Shir2012, Sun2017, MooreBrif2012, Shao2024} (1) maximizing the final-time population of the first excited vibrational state of the asymmetric stretch mode in isotopologue $A$ and (2) maximizing the ratio of these populations between isotopologues $A$ and $B$. The respective objective functionals are
\begin{align} \label{eq:J_1} 
    J_{1}[E_{\mathrm{c}}(\cdot)] &= P_{\nu = 1}^A (t_{\mathrm{f}}) , \\
    J_{2}[E_{\mathrm{c}}(\cdot)] &= \frac{P_{\nu = 1}^A (t_{\mathrm{f}})}{P_{\nu = 1}^B (t_{\mathrm{f}})} ,
    \label{eq:J_2}
\end{align}
where $P_{\nu}^A(t)$ and $P_{\nu}^B(t)$ are the populations at time $t$ of the vibrational state $|\nu\rangle$ ($\nu = 0,1,\ldots$) of the asymmetric stretch mode in isotopologues $A$ and $B$, respectively.

We report results of two optimizations that differ by the choice of isotopologues $A$ and $B$ in eqn~\eqref{eq:J_1} and \eqref{eq:J_2}: 
\begin{description}
    \item[(I)] $A=$~\UFive{} and $B=$~\UEight,
    \item[(II)] $A=$~\UEight{} and $B=$~\UFive.
\end{description}
Specifically, the control-pulse parameters (listed in Table \ref{tbl:OptParams}) were optimized using the MOEA/D algorithm, \cite{Zhang2007} as implemented in the \texttt{pagmo} package.\cite{Biscani2020} In each of the optimizations, a population of 100 individuals was evolved for 100 generations, thus evaluating $10^4$ control solutions. For each solution, the 2D nuclear wavepacket was propagated with MCTDH over $1500$~fs with a time step of $1$~fs. As shown below, the choice of $t_{\mathrm{f}} = 1500$~fs is sufficient for an optimal control pulse to induce isotope-differentiating dynamics, while it is shorter than vibrational coherence times in uranyl species under appropriate low-temperature conditions (\emph{e.g.\@} jet-cooled gas-phase uranyl complexes,~\cite{Dietz1982} and uranyl tetrachloride compounds in lattice solvents at $100$~K\cite{Schnaars2014}). 

The dual-objective optimization is beneficial, since the objective (1) alone would not guarantee isotopic selectivity and the objective (2) alone would not guarantee a sufficiently large excited vibrational population to be observed spectroscopically. However, these two objectives are competing against each other (\emph{i.e.\@} maximizing one hinders the other and vice versa), resulting in a Pareto front that represents the trade-off between them.\cite{Chakrabarti2008b, Sun2017} The emergence of such Pareto fronts is clearly seen in Fig.~\ref{fig:Pareto}, where the left and right panels are scatter plots showing pairs of $(J_1, J_2)$ values for all control solutions evaluated in the 2D model in optimizations (I) and (II), respectively.

Both optimizations (I) and (II) were performed twice to evaluate different lower bounds on the frequency spacings $\Delta_i$ (see eqn~\eqref{eq:E_full} and Table~\ref{tbl:OptParams}). 
The bounds were set to $[0.0, 0.25]\, \bar{\omega}^{(\mathrm{f})}_{\mathrm{a}}$ and $[0.1, 0.25]\, \bar{\omega}^{(\mathrm{f})}_{\mathrm{a}}$ for the first and second trials, respectively. For each trial, we investigated how well optimal solutions obtained in the 2D model performed when evaluated in the 3D model. Generally, the performance (in terms of objective values $J_1$ and $J_2$) of a solution optimal in the 2D model degrades when it is evaluated in the 3D model, though the severity of this drop varies across different solutions. We found that in the 2D-to-3D model transfer, the performance of optimal solutions for optimization (I) is better preserved when the lower bound on $\Delta_i$ is $0.1\, \bar{\omega}^{(\mathrm{f})}_{\mathrm{a}}$, whereas optimal solutions for optimization (II) transfer better with the lower bound of $0$. Therefore, the results presented here for optimizations (I) and (II) utilize the $\Delta_i$ bounds of $[0.1, 0.25]\, \bar{\omega}^{(\mathrm{f})}_{\mathrm{a}}$ and $[0.0, 0.25]\, \bar{\omega}^{(\mathrm{f})}_{\mathrm{a}}$, respectively. Multiple objectives and control field constraints (arising from field parameterization and parameter bounds) may introduce local traps in the control landscape.\cite{Riviello2015} Consequently, a solution that is globally optimal for the 2D model may fall near such a local trap in the 3D model's landscape, which explains why the transferability of solutions between the models is sensitive to changes in the constraints.

\subsection{Dynamics driven by the optimal control pulses}
\label{sec:optimal_dynamics}

To maximize the spectral differences between the isotopologues, we selected the optimal solution with the maximum population ratio from each optimization. Objective values for these optimal solutions, computed in the 2D model, are shown as red dots in Fig.~\ref{fig:Pareto}(a) and Fig.~\ref{fig:Pareto}(b) for optimizations (I) and (II), respectively. The vibrational dynamics driven by the optimal control pulses are recomputed in the 3D model and transfer well from the 2D model under perfect alignment of the \uranyl{} internuclear axis along the electric field vector of the control pulse ($\beta = 0$). The population ratio (the $J_2$ objective value) drops from around $10^5$ in the 2D model but remains on the order of $10^4$--$10^3$ in the 3D model with $\beta = 0$. 

Figure~\ref{fig:Pop_opt} shows key descriptors of the optimally controlled dynamics obtained in the full 3D model for optimizations (I) and (II) in the left and right columns of plots, respectively. Plots in the first row (Fig.~\ref{fig:Pop_opt}(a) and \ref{fig:Pop_opt}(e)) show the time-dependent optimal control fields (their pulse parameters are listed in Table~S9). Plots in the second row (Fig.~\ref{fig:Pop_opt}(b) and \ref{fig:Pop_opt}(f)) show the time-dependent populations of the first excited vibrational state of the asymmetric stretch mode in the case with perfect alignment. Plots in the third row (Fig.~\ref{fig:Pop_opt}(c) and \ref{fig:Pop_opt}(g)) show the time-dependent expectation values of the dipole moment in the case with perfect alignment. Finally, plots in the fourth row (Fig.~\ref{fig:Pop_opt}(d) and \ref{fig:Pop_opt}(h)) show the time-dependent populations of the first excited vibrational state of the asymmetric stretch mode obtained by averaging over $\beta \in [0, \pi]$ in the case where the internuclear axis is randomly oriented relative to the control field.

The control mechanism that differentiates the isotopologues through ultrafast vibrational excitations resembles the ``pump-dump'' scheme,\cite{Tannor1985, Tannor1986} originally proposed in the context of electronic excitations. The first sub-pulse of the control field drives a considerable fraction of vibrational population into the excited states (reaching a maximum of up to $\sim 10$\% for $\nu = 1$, with the higher states having progressively smaller populations, as shown in Figs. S4 and S5). Subsequently, the second sub-pulse drives the majority of the excited population back to the ground state ($\nu = 0$). Crucially, however, isotopologue $A$ retains a much larger post-pulse population in the $\nu = 1$ state than isotopologue $B$ does. In the case with perfect alignment, the residual $\nu = 1$ population for isotopologue $A$ is on the order of 0.01\% to 0.10\%, which, albeit small, is at least three orders of magnitude larger than that for isotopologue $B$. As a consequence, the vibrational wavepacket for isotopologue $A$ exhibits noticeable post-pulse oscillations of the time-dependent dipole moment, while these oscillations are almost completely suppressed for isotopologue $B$.

These isotopic differences are much less pronounced, yet still persist after averaging over the orientation angle $\beta$. As Figs.~\ref{fig:Pop_opt}(d) and \ref{fig:Pop_opt}(h) reveal, orientation averaging only mildly affects the persistent $\nu = 1$ population of target isotopologue $A$, but substantially alters that of isotopologue $B$, thereby degrading the $A$-to-$B$ population ratio. Specifically, under orientation averaging, the optimal pulse for $A=$~\UFive{} retains 0.021\% of the \UFive{} $\nu = 1$ population (Fig.~\ref{fig:Pop_opt}(d)), compared to 0.036\% under perfect alignment, but the population ratio of \UFive{} to \UEight{} drops from $4.3 \times 10^{3}$ to $1.4 \times 10^{2}$. The dynamics optimized for $A=$~\UEight{} are even more affected: the orientation-averaged \UEight{} $\nu = 1$ population falls to 0.046\% and the population ratio of \UEight{} to \UFive{} collapses to $\sim 2.5$ (Fig.~\ref{fig:Pop_opt}(h)), down from 0.16\% and $1.5 \times 10^{4}$, respectively, under perfect alignment. The stark difference in how optimizations (I) and (II) respond to orientation averaging likely stems from the specific characteristics of the chosen optimal solutions. More broadly, the general decrease in isotope selectivity occurs because almost completely de-populating the $\nu = 1$ state for only one of the isotopologues requires a precise interference pattern of vibrational amplitudes, which cannot be maintained simultaneously across all orientations. Nevertheless, it is remarkable that control dynamics calculated in a reduced-dimensionality model can faithfully translate to a higher-dimensionality model, partially retaining their unique attributes even after orientation averaging.

Dynamics depicted in Fig.~\ref{fig:Pop_opt} demonstrate that the optimally controlled vibrational processes resulting in the isotopic discrimination are completed in less than $1$~ps. Therefore, we expect the key results obtained in this work by ignoring all environmental effects to remain qualitatively valid under conditions where vibrational coherence times exceed about $2$~ps. Such coherence times for uranyl-containing species are achievable at temperatures in the range of $77$--$100$~K.\cite{Schnaars2014} In contrast, resolving isotope-dependent spectral shifts narrower than $1$~\cminv{} in \uranyl{} (see Table S5)  via traditional IR spectroscopy would require temperatures below $10$~K to suppress inhomogeneous broadening due to the ``rotational envelope.'' 

\subsection{Simulating spectroscopic measurements} 
\label{sec:spectra}

Vibrational excited-state populations can be observed experimentally with different time-resolved spectroscopy techniques.\cite{Morichika2024, Ou2024, Ross2024} In this work, we consider a weak IR pulse that probes the \uranyl{} vibrational wavepackets produced by the optimal control fields and calculate resulting dispersed absorption spectra. We employ the non-perturbative expression for the dispersed absorption spectrum,\cite{Mukamel1995, Tannor2006} applicable to pump-probe measurements:\cite{Seidner1995} 
\begin{equation}
    \label{eq:S_disp}
    S_{\mathrm{disp}}(\omega) = \frac{2 \omega \;\mathrm{Im} \left[  \tilde{\mathbf{E}}_{\mathrm{p}}^{*}(\omega) \cdot \tilde{\bm{\mu}}(\omega) \right] }{c \varepsilon_0 n(\omega) \int_{-\infty}^{\infty}d\omega |\tilde{E}_{\mathrm{p}}(\omega)|^2}  ,
\end{equation}
where $n(\omega)$ is the sample's refractive index and
\begin{align}
    \tilde{\mathbf{E}}_{\mathrm{p}}(\omega) = \int_{ - \infty}^{\infty} dt \exp(i\omega t) \mathbf{E}_{\mathrm{p}}(t) \label{eq:Seidner_E_tilde} , \\
    \tilde{\bm{\mu}}(\omega) = \int_{ - \infty}^{\infty} dt \exp(i\omega t) \langle \bm{\mu} \rangle (t) 
\end{align}
are the Fourier transforms of the probe's electric field and the dipole moment's expectation value, respectively. $S_{\mathrm{disp}}(\omega)$ has the units of Area~$\times$~Time, and its atomic unit is $1$~a.u.\@ (Area~$\times$~Time) $\approx 6.77357 \times 10^{-38}$~m$^2$/Hz $= 677.357$~barn/THz. Through its dependence on the dipole moment, the spectrum encodes information about the vibrational excitation  during the measurement. As seen in Fig.~\ref{fig:Pop_opt}, maximizing/minimizing the population of the first excited vibrational state maximizes/minimizes the amplitude of dipole moment oscillations and, according to eqn~\eqref{eq:S_disp}, should maximize/minimize the absolute magnitude of the absorption signal. Correspondingly, applying the control fields that maximize the population ratios between the isotopologues should result in maximum isotopic differences in the spectra. 

\begin{figure*}[!ht]
\centering
  \includegraphics[width = 0.80\linewidth]{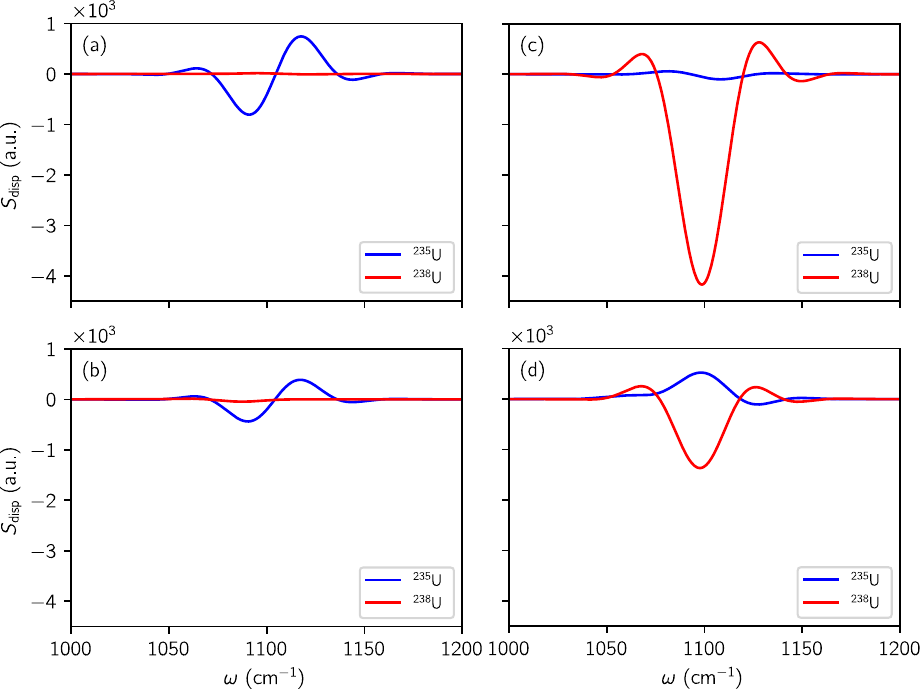}
  \caption{Dispersed absorption spectra, $S_{\mathrm{disp}}(\omega)$, obtained by simulating IR probe measurements of the \uranyl{} vibrational wavepackets prepared by the optimal control fields. Plots in the left and right columns show results for optimizations (I) and (II), respectively. (a), (c) Spectra in the case with perfect alignment of the internuclear axis to the control field ($\beta = 0$). (b), (d) Spectra obtained by averaging over $\beta \in [0, \pi]$ in the case with random orientation of the internuclear axis.}
  \label{fig:spectra}
\end{figure*} 

To obtain the time-dependent expectation value of the dipole moment during the measurement process, we simulate the quantum dynamics influenced by the probe pulse $\mathbf{E}_{\mathrm{p}}(t)$, with MCTDH in the full 3D vibrational model. The initial  wavepackets for these  calculations are set to be the ones produced at $t = t_{\mathrm{f}}$ by the simulations of the optimal-control-driven dynamics. These wavepackets are propagated for $1500$~fs after $t = t_{\mathrm{f}}$ with a time step of $1$~fs. We set the angle $\alpha$ between the control and probe fields (see Fig.~\ref{fig:UO2}) equal to the magic angle $\alpha_{\mathrm{m}} = \arccos(1/\sqrt{3}) \approx 54.7356^{\circ}$ used in IR-pump, IR-probe experiments.\cite{Morichika2024} 

Three modifications to the dipole signal are applied in the computations of the probe-induced dynamics. First, the array of dipole-moment values is lengthened in time by padding it with zeros to smooth out its Fourier transform. Second, the dipole is multiplied by a damping function $g(t) = \cos{ \left( \frac{\pi t}{2 T} \right)} \Theta \left( t, 1 - \frac{t}{T} \right)$, where $\Theta$ is the Heaviside step function, to mitigate the spectral artifacts caused by ending the simulation at a finite time $T$ (the Gibbs phenomenon).\cite{MCTDH2000} Third, the probe-induced propagation is also performed starting from the unperturbed vibrational ground state and the resulting time-dependent dipole is subtracted from that obtained when the probe-induced dynamics starts from the wavepacket produced by the optimal control field. This subtraction is analogous to removing the probe-only background in pump-probe measurements.

The temporal shape of the probe field is chosen to be a standard transform-limited pulse,
\begin{equation} \label{eq:E_p}
    E_{\mathrm{p}}(t) = E_{0,\mathrm{p}} \exp\left[ \frac{-(t - \tau_{\mathrm{p}})^2}{2\sigma_{\mathrm{p}}^2}\right] \cos \left(\omega_{\mathrm{p}} t \right),
\end{equation}
centered at $\tau_{\mathrm{p}} = t_{\mathrm{f}} + 750$~fs and with a root-mean-square width $\sigma_{\mathrm{p}} = 187.5$~fs. The central frequency of the probe pulse, $\omega_{\mathrm{p}}$, is set equal to $\bar{\omega}^{(\mathrm{f})}_{\mathrm{a}}$, the isotopologue-average of the fundamental  frequency for the asymmetric stretch mode (see Table~S5). Importantly, this value is different in the 2D and 3D models due to mode-coupling, and defining both the control-pulse  parameters ($\omega_i$ and $\Delta_i$ in Table \ref{tbl:OptParams}) and the probe-pulse central frequency ($\omega_{\mathrm{p}}$) relative to a model-dependent value of $\bar{\omega}^{(\mathrm{f})}_{\mathrm{a}}$ (instead of a fixed value) facilitates the transferability of the dynamics optimized in 2D to the 3D model. The maximum strength of the probe field, $E_{0,\mathrm{p}}$, is set to $10^{3}$~V/m, six orders of magnitude weaker than the control field, to minimally perturb the system, enabling the signal to be dominated by the time-dependent polarization induced by the optimal control field. 

Figure~\ref{fig:spectra} presents dispersed absorption spectra calculated for \UFive{} and \UEight. Plots in the left and right columns show results for the optimal control fields obtained in optimizations (I) and (II), respectively. 
Spectra shown in Fig.~\ref{fig:spectra}(a) and \ref{fig:spectra}(c), obtained in the case of perfect alignment ($\beta = 0$), reveal pronounced isotopic discrimination, with a strong signal from isotopologue $A$, while that from isotopologue $B$ is dramatically suppressed. Spectra shown in Fig.~\ref{fig:spectra}(b) and \ref{fig:spectra}(d), obtained by averaging over $\beta \in [0, \pi]$ in the case with random orientation of the internuclear axis, exhibit a reduced degree of isotopic selectivity, where now the signal from isotopologue $A$ is weakened, while that from isotopologue $B$ is attenuated to a lesser degree. Nonetheless, even under the orientation averaging, the differences in the spectra suggest that discrimination between \UFive{} and \UEight{} may be possible under favorable signal-to-noise conditions.


\section{Conclusions}

In this work, we present a theoretical study of ultrafast vibrational dynamics in the uranyl ion, driven by an optimally shaped IR pulse, which results in observable differences between vibrational populations and IR spectra of the \UFive{} and \UEight{} isotopologues. Our computational approach combines high-level electronic structure theory, quantum dynamics of nuclear wavepackets with a non-perturbative treatment of light-matter interactions, and optimization of control-field parameters, to identify pulse shapes that maximally differentiate the vibrational dynamics of the isotopologues. Specifically, we performed global multiobjective optimizations seeking to simultaneously maximize the population of the first excited vibrational state ($\nu = 1$) of the asymmetric stretch mode in isotopologue $A$ and the ratio of these populations between isotopologues $A$ and $B$. One choice is $A=$~\UFive, $B=$~\UEight, and the reverse one is $A=$~\UEight, $B=$~\UFive, resulting in two distinct optimizations. 

Under the parameterization imposed on the control pulse (it consists of two sequential sub-pulses with Gaussian envelopes and several frequency components), the optimal control mechanism is similar to the ``pump-dump'' scheme. The first sub-pulse excites the vibrational population and the second sub-pulse selectively drives it back to the ground state. The key component of this mechanism is the ability of the optimal control pulses to achieve a much higher degree of de-excitation for isotopologue $B$, while isotopologue $A$ retains a substantial population in the $\nu = 1$ state resulting in persistent dipole-moment oscillations. In the case where the internuclear axis of \uranyl{} is aligned to the control field by a preliminary pulse, the suppression of the vibrational excitation for isotopologue $B$ is very strong (the achieved population ratios exceed $10^3$), while in the case where the internuclear axis is randomly oriented, the isotopic differences are less profound but still observable.

The differences in vibrational populations between the isotopologues are clearly reflected in the calculated IR dispersed absorption spectra, indicating that spectroscopic detection techniques could provide a viable path for resolving isotope-dependent intrinsic molecular dynamics. Besides IR spectroscopy, X-ray/XUV transient absorption spectroscopy has been demonstrated to be extremely sensitive to nuclear motion,\cite{Ou2024, Ross2024} being able to resolve nuclear wavepacket excursions on the order of $10^{-3}$ \AA,\cite{Ross2024} and it could be considered as an alternative probing method.

\uranyl{} in the gas phase is a tractable model system, which we selected because it is the fundamental moiety shared by diverse uranyl-containing species. An important result of this study is the transferability of outcomes of computationally tractable reduced-dimensionality optimizations to a larger-dimensionality model. 
This concept could be extrapolated to target key degrees of freedom in larger molecules, including but not limited to uranyl compounds. Such future work could also consider relaxing parameterization constraints on control pulses, which has been shown to improve optimization convergence.\cite{Brif2010, Riviello2015} Finally, we note that scaling this computational approach to more complex systems is increasingly feasible through the use of machine learning to construct high-dimensional potential energy and dipole surfaces.\cite{Unke2019, Batzner2022, Musaelian2023, Batatia2022, Zhang2024} Altogether, high-level theoretical tools for calculating shaped-pulse-driven quantum dynamics have made significant strides toward complementary understanding of corresponding experiments, which has been an outstanding challenge in fields employing ultrafast lasers to manipulate molecular dynamics and reactions.

\section*{Conflicts of interest}
There are no conflicts to declare.

\section*{Data availability}
The data supporting this article have been included as part of the supplementary information (SI). Supplementary information: additional details on electronic structure calculations, quantum dynamics, optimization of control field parameters, and calculation of control field characteristics. See DOI:  00.0000/00000000. All electronic structure and MCTDH output files needed to reproduce the results presented in this work are uploaded to a Zenodo repository [URL here].

\section*{Acknowledgements}

This work was funded by the U.S. DOE National Nuclear Security Administration, Office of Defense Nuclear Nonproliferation Research and Development. Sandia National Laboratories is a multi-mission laboratory managed and operated by National Technology \& Engineering Solutions of Sandia, LLC (NTESS), a wholly owned subsidiary of Honeywell International Inc., for the U.S. Department of Energy’s National Nuclear Security Administration (DOE/NNSA) under contract DE-NA0003525. This written work is authored by an employee of NTESS. The employee, not NTESS, owns the right, title and interest in and to the written work and is responsible for its contents. Any subjective views or opinions that might be expressed in the written work do not necessarily represent the views of the U.S. Government. The publisher acknowledges that the U.S. Government retains a non-exclusive, paid-up, irrevocable, world-wide license to publish or reproduce the published form of this written work or allow others to do so, for U.S. Government purposes. The DOE will provide public access to results of federally sponsored research in accordance with the DOE Public Access Plan.



\balance


\bibliography{References} 
\bibliographystyle{rsc} 
\end{document}